\documentclass[ reprint,
superscriptaddress,
nobibnotes,
amsmath,amssymb,
aps,
prx,onecolumn
]{revtex4-2}

\usepackage[utf8]{inputenc}
\usepackage{amsmath}
\usepackage{amsfonts}
\usepackage{amssymb}
\usepackage{graphicx}
\usepackage{color}
\usepackage{txfonts}
\usepackage{float}
\usepackage[titletoc]{appendix}
\usepackage[colorlinks={true}]{hyperref}
\hypersetup{
    citecolor={blue},
    filecolor={blue},
    linkcolor={blue},
    urlcolor={black}
}

\usepackage{graphicx,epsfig,epstopdf}
\usepackage{amsmath} 
\usepackage{bm}
\usepackage{color}
\usepackage{subfig}
\usepackage{caption}
\usepackage{amssymb} 
\DeclareMathAlphabet{\mathcal}{OMS}{cmsy}{m}{n}
\newcommand{\be}{\begin{eqnarray}}
\newcommand{\bc}{\begin{center}}
\newcommand{\ec}{\end{center}}

\newcommand{\nn}{\nonumber}

\newcommand{\ex}[1]{\langle#1\rangle}

\usepackage{centernot}
\usepackage{cancel}

\begin{document}

\title{Data analytics via quantum optimization algorithms}

\author{Arunangshu Debnath}
\email{arunangshu.debnath@desy.de}
\email{arunangshu@episteme99.com}
\affiliation{Episteme99 UG, Hamburg, Germany}

\begin{abstract}
In time-resolved measurements, standard practices involve collecting data sequentially over a specified period of time. In addition to features within a single data frame, temporal correlation features across data frames offer critical information.
In this article, we demonstrate, using the feedback-based Quantum Approximate Optimization Algorithm, that meaningful inferences beyond visual pattern recognition can be extracted regarding the temporal correlations between such data frames. The analysis is based on finding the maximum independent set of a graph, or, alternatively, the maximum clique of the corresponding complementary graph.
\end{abstract}

\pacs{Valid PACS appear here}

\maketitle
%\tableofcontents
\section{Introduction}
The Quantum Approximate Optimization Algorithm (QAOA) is a variational quantum algorithm designed to find optimal solutions for combinatorial optimization problems \cite{farhi2016quantum, farhi2020quantum, bharti2022noisy,zhou2020quantum}. Like other variational ansatzes, it uses a parameterized quantum circuit to search for the most feasible solution by evolving a suitably prepared quantum state. The protocol involves both classical and quantum processors. The measured observable, which corresponds to the objective function, is evaluated over the final state on the quantum hardware and is used by the classical optimizer to iteratively tune the circuit parameters. The iterative scheme continues until the final quantum state encodes the optimal solution.
Over the years, several refinements of the original QAOA algorithm have been proposed to improve algorithmic performance and problem tractability; for a succinct review, see \cite{blekos2024review}.
%\cite{magann2022feedback, magann2022lyapunov, zhu2022adaptive, sakai2024linearly, yu2022quantum, arai2025scalable, malla2024feedback}.
These refinements include: wiser selection of variational parameter initialization strategies to accelerate optimization, preparation of a tailored starting state for efficient navigation of the search space, and several others which modify the ansatz itself (dynamically select variational parameters and operators) to accommodate a broader spectrum of problem instances \cite{blekos2024review, egger2021warm, zhu2022adaptive}. Complementing these strategies, techniques have been introduced that extend the ansatz by incorporating additional Hamiltonian terms. For example, \cite{wurtz2022counterdiabaticity, chandarana2022digitized, vcepaite2023counterdiabatic} demonstrated that systematically introducing compensating counter-adiabatic terms can significantly reduce the circuit depth necessary for convergence, thereby allowing for the treatment of larger problem instances. Such approaches would require the evaluation of an increasingly large number of nested commutator terms in order to accurately estimate the counter-adiabatic terms. In \cite{magann2022feedback, magann2022lyapunov}, the authors developed an extension of the standard QAOA protocol. Termed the Feedback-based Algorithm for Quantum Optimization (FALQON) \cite{magann2022feedback, magann2022lyapunov}, it proposes an alternative to gradient-based parameter updating by relying on hardware measurements of a new set of operators over the instantaneous quantum state. In principle, it is adaptable to the sequential construction of QAOA layers, allowing a monotonic increase or decrease of the objective function until convergence is reached. Recent work has numerically focused on multi-objective optimization problems \cite{kotil2025quantum}.\\
Several data analytics tasks can be recast as graph problems. Combined with the fact that QAOA can be applied to analyze graph properties, data analytics via QAOA offers an interesting avenue toward a useful quantum-hardware-in-the-loop workflow. Extracting insights from microscopy images presents routine challenges; while several classical methods commonly serve this purpose, a graphical mapping approach can be particularly useful for analyzing imaging datasets.
In this article, we focus on microscopy image data and use maximum independent set and maximum clique formulations to analyze correlation properties across sequences of image datasets. The utility of this approach is illustrated using the feedback-assisted Quantum Approximate Optimization Algorithm applied to a small, tractable problem. In Section~\ref{sec:theory}, we revisit the original QAOA formulation and illustrate the feedback-based extension. Subsequently, in Section~\ref{subsec:app}, we present the results, and in Section~\ref{sec:conclusion}, we discuss the broader applicability and highlight the challenges.

\section{Theory}\label{sec:theory}
\subsection{Quantum Approximate Optimization Algorithm}\label{subsec:qaoa}
In the standard QAOA workflow, the combinatorial optimization problem oracle is translated into a symbolic polynomial expression which is then mapped to a cost Hamiltonian $H_p$. The expectation value of this Hamiltonian, which encodes the specific problem instance, defines the objective function.
\begin{align*}
  F_{p}(\bm{\gamma},\bm{\beta})=\langle\psi_{p}(\bm{\gamma},\bm{\beta})|H_{P}|\psi_{p}(\bm{\gamma},\bm{\beta})\rangle  
\end{align*}
where $|\psi_{p}(\bm{\gamma},\bm{\beta})\rangle$ is the $p$-level QAOA variational wavefunction parametrized by $\bm{\gamma},\bm{\beta}$, 
\begin{align}
    |\psi_{p}(\bm{\gamma},\bm{\beta})\rangle &=\exp(-i\beta_{p}H_{Q}) \nn\\&
    \prod_{k=1}^{p-1}\exp(-i\gamma_{k}H_{P})\exp(-i\beta_{k}H_{Q})|\psi_{0}\rangle
\end{align}
The objective function is evaluated on quantum hardware, with the resulting outcomes passed to a classical processor. An updated set of parameters is subsequently returned to the quantum hardware, and the hybrid routine is iterated until convergence.\\
An extension to the traditional QAOA based on differential equation based formulation can be derived. The protocol starts from the Heisenberg equation of motion for a general observable $O(t)$ evolving under Hamiltonian $H= H_p + \beta(t) H_m$
\begin{align}
   & i\frac{d}{dt}\ex{O(t)} =\ex{[O, H_{}]}  = \ex{[O, H_p]} - \sum_k \ex{[O, H_m]} \beta_k(t)
\end{align}
If the observable $O(t)$ commutes with the cost Hamiltonian and is explicitly time-independent, its equation of motion involves a commutator of the cost Hamiltonian with the mixing Hamiltonian, as indicated in the last equality above. For the QAOA cost function where the observable is the cost Hamiltonian, the condition of monotonic increase or decrease of the observable yields: $  \frac{d}{dt} \langle H_c\rangle_t = 
    i \beta(t)\langle [H_d, H_c] \rangle_t \leq 0$
Choosing the replacement $\beta(t) = - \langle \psi(t) \vert{} i [H_d, H_c] \vert{} \psi(t) \rangle$ yields $\frac{d}{dt} \langle H_c\rangle_t = -\vert{}\langle i[H_d, H_c] \rangle_t\vert{}^2 \leq 0$, which ensures a monotonic decrease of the expectation value. \\
The quantum circuit implementation of the protocol requires identifying the propagator; it begins by analyzing the time-discretized, Trotter-expanded propagator, which leads to the target unitary evolution, given by
\begin{align}
U(T) &= \mathcal{T} \exp \Big[ -i \int_{0}^{T} H(t) , dt \Big] \approx \mathcal{T} \exp \Big[ -i \sum_{k = 0}^{T/\Delta t} H(k\Delta t) , \Delta t \Big] \nn\
&\approx e^{-i\beta_n H_d \Delta t} e^{-iH_c \Delta t} \cdots e^{-i\beta_1 H_d \Delta t} e^{-iH_c \Delta t} \nn\
&= U_d(\beta_n) U_c \cdots U_d(\beta_1) U_c.
\end{align}

For a given problem formulation, finding the control term leads to evaluating the commutator $i\langle [H_d, H_c] \rangle_t$ over the instantaneous state of the system. Because the protocol uses this control term to sequentially update the quantum circuit at the next iteration, $\beta_{k+1} = -A_k = -A(k\Delta t)$, it is termed feedback.\\
Given an undirected graph $G = (V, E)$, the maximum clique problem finds the complete subgraph $C \subseteq V$ of maximal cardinality. Previous work has shown that the problem can be encoded as a quantum-hardware-amenable Ising-type Hamiltonian and solved using variational quantum algorithms. The cost Hamiltonian $H_c$ is defined as $H_c = \frac{3}{4} \sum_{(i, j) \in E(\bar{G})} (Z_i Z_j - Z_i - Z_j) + \sum_{i \in V(G)} Z_i$, where $Z_i$ is the Pauli-$Z$ operator acting on qubit $i$ (with eigenvalues in $\{\pm 1\}$). Equivalently, the task is formulated as a constrained minimization problem over the complementary graph $\bar{G} = (V, \bar{E})$. The mixer Hamiltonian $H_d$ is given by $H_d = \sum_{i \in V(G)} X_i$, where $[H_d, H_c] \neq 0$ acts as the residual driving term.\\
The feedback-based protocol proposed earlier avoids the outer optimization stage in the classical loop, instead relying on a sequential update rule governed by the instantaneous state. The latter is determined by the expectation value $A \equiv i [H_d, H_c]$, which leads to 
\begin{align}
    i [H_d, H_c] &= \frac{3}{2} \sum_{k \in V(G)} \sum_{(i, j) \in E(\bar{G})} ( \delta_{ki} Y_k Z_j + \delta_{kj} Z_i Y_k - (\delta_{ki} \nn\\&
    + \delta_{kj}) Y_k ) + 2 \sum_{i \in V(G)} Y_i.
    \label{eq:falqon_operator}
\end{align}
The evaluation above relies on the standard Pauli commutation rules: $[X_k, Z_j] = -2i \delta_{kj} Y_k$ and $[X_k, Z_i Z_j] = -2i \delta_{ik} Y_k Z_j - 2i \delta_{jk} Z_i Y_k$.
\subsection{Applications}\label{subsec:app}
In time-resolved spectroscopies and imaging measurements, datasets are typically acquired using an array detector sensitive to incoming photons within a specified energy window, resulting in a sequence of images \cite{debnath2026entangled, debnath2026photon, debnath2023theory}. In each of these images, aggregates of pixel properties carry spatial information about the underlying object. Such properties are often captured as ordered sequences of pixels known as patches. These aggregated properties can be represented compactly as graphs, which, with an appropriate choice of features, preserve inter-pixel relationships. Analogous to the image-embedding problem, mapping an image onto a graph encodes pixel values and their relationships into node and edge attributes, respectively, so that similarity in pixel space is preserved in graph space.\\
In the simplest case, an image is treated as a numerical array in which additional features are incorporated alongside pixel intensities. Subsequently, the image is converted into a graph by identifying each pixel as a node and representing inter-pixel relations as weighted edges. For a general graph, further reduction can be achieved by retaining only local neighborhood interactions.
In this work, our primary objective is to construct a mapping in which node similarity in the embedding space reflects similarity within the original graph. We construct similarity matrices using various distance metrics and thresholds to generate the graphs, whose properties are subsequently analyzed using hybrid quantum-classical algorithms. The image-to-graph workflow proceeds as follows. First, an image is segmented into patches, and each patch is mapped to a feature vector $\mathbf{x}_i \in \mathbb{R}^D$, yielding the feature matrix $X = [\mathbf{x}_1, \mathbf{x}_2, \dots, \mathbf{x}_n],$ where $D$ is the feature dimension and $i \in \{1, \dots, N\}$ (see notation flag below: $n$ vs. $N$). For a grayscale image, pixel intensities serve as the features; for array-detector data recorded within a specified energy window, photon intensity is used as the sole feature. These feature vectors define an unordered set of nodes, $V = \{v_1, v_2, \dots, v_n\}$. Finally, we compute the pairwise similarity matrix using the Euclidean metric to obtain a complete weighted graph.
\section{Conclusion} \label{sec:conclusion}
In this article, we reformulated the problem of finding correlations between image frames as a maximum clique problem and used the sequential feedback-based QAOA ansatz to solve it. In graph theory, node embedding maps graph nodes into a $d$-dimensional embedding space, providing a lower-dimensional representation in which similar nodes are positioned closer together. If images are subdivided into patches and each patch is used to define a graph property, the number of effective nodes can still be large. Applying spectral clustering to the datasets prior to encoding can reduce the size of the graph.\\
Intrinsic hardware imperfections present major bottlenecks to algorithmic accuracy, scalability, and execution speed. For instance, noise sources that are correlated across spatial sites or time intervals severely impede scalability when tackling large-scale problems. Furthermore, localized noise restricts viable circuit depth by degrading overall performance and can inadvertently drive the classical optimizer toward unproductive barren plateaus. While most of these imperfections are widely acknowledged and remain the focus of intensive mitigation efforts, QAOA stands as a promising candidate for achieving a quantum advantage over purely classical counterparts. \\
It is well established that an accurate implementation of QAOA fundamentally necessitates a sufficiently large number of circuit layers, $p$. Qubit quality (e.g., coherence and fidelity), the number of two-qubit conditional operations, and the ability to produce shaped pulses largely determine the successful execution of deep quantum circuits.
Extensions mentioned in the introduction, encompassing approaches such as counter-adiabatic protocols, selective sampling of initial conditions, and parity encodings, could potentially achieve rapid convergence for multi-schedule QAOA just as they do in the single-schedule case, though this remains to be explored.
The incorporation of error estimation and suppression techniques, combined with efficient pulse shaping or programmable photonic excitations, should be promising for problems where QAOA solutions must be generated in a high-throughput manner \cite{kim2026dqaoa, wauters2020reinforcement, zhu2022adaptive, dreier2025connectivity, sachdeva2026integrated}. \\
The advantage of the presented approach is that hardware noise and operational imperfections are incorporated dynamically through state averaging without explicitly affecting the gradient during optimization. However, the sequence of $\beta$ parameters is updated iteratively using information extracted from the resulting quantum state at each step, and characterizing the quantum state at the end of each iteration remains a nontrivial task. Even when the cost function is known to high accuracy, errors in implementing the propagators and the approximate nature of the sequential update due to uncertainty in the measured state can present challenges.
The presented frameworks can also be incorporated into sequential decision-making workflows, such as discrimination between image frames. For NISQ hardware, such strategies can have interesting interpretations at the analog level \cite{kim2022rydberg, finvzgar2025counterdiabatic, bombieri2025quantum, dalyac2023exploring, tibaldi2025analog}. It boils down to identifying a set of pulses that maximizes individual success probabilities while also amplifying discrimination between those outcomes. Using advanced pulse shaping to co-optimize two or more optimization tasks across different hardware platforms is an interesting proposal. Complex planning tasks can be decomposed into smaller subproblems, and each multi-objective schedule can be used to drive subsequent decisions.

\begin{acknowledgments}
A.D. acknowledges funding from IFB (Hamburgische Investitions- und Förderbank), Hamburg, and infrastructure facilities made available via Start-up Labs Bahrenfeld, Hamburg, Germany.
\end{acknowledgments}

\bibliography{apssamp}
\end{document}